\documentclass[preprint,amsmath,amssymb,aps,prd,a4paper]{revtex4-2}

\usepackage{graphicx}
\usepackage{bm}
\usepackage{slashed}
\usepackage[colorlinks=true,linkcolor=blue,citecolor=blue,urlcolor=blue]{hyperref}

\newcommand{\kperp}{\bm{k}_{\perp}}
\newcommand{\GeV}{\,\mathrm{GeV}}
\newcommand{\MeVfm}{\,\mathrm{MeV/fm}}

\begin{document}
\title{Pion Twist-3 Parton Distribution \texorpdfstring{$\bm{e(x)}$}{e(x)} and Its Relation to the Transverse Color Force on the Quark}

\author{Satyajit Puhan}
\email{puhansatyajit@gmail.com}
\affiliation{Institute of Physics, Academia Sinica, Taipei 11529, Taiwan}

\date{\today}

\begin{abstract}
In deep inelastic scattering, the struck quark leaves the target through the color field of the spectators. The
average transverse force of this field on the quark, just after it absorbs the virtual photon, is given by a twist-3
quark--gluon--quark matrix element. For a transversely polarized quark in the pion, this force is proportional to the $x^{2}$
moment of the genuine twist-3 part of the chiral-odd distribution $e(x)$. We have calculated this force for the $u$ quark in $\pi^{+}$ using the light-cone quark model
with one dynamical gluon, in which the pion state contains a $|q\bar qg\rangle$ sector in addition to the valence
$|q\bar q\rangle$ sector. The gluon is emitted and absorbed by the valence quark and antiquark, and the
$|q\bar qg\rangle$ wave function is obtained from the valence one through the quark--gluon vertex of light-front QCD. The genuine twist-3 part of $e(x)$ comes from the overlap of the two sectors and changes sign once, as in recent Dyson--Schwinger
calculations. The force is $-10.80\MeVfm$ at the model scale and $-5.26\MeVfm$ at $Q^{2}=5\GeV^{2}$. Quarks with small
and large momentum fractions are pushed in opposite directions, and the quarks with large momentum fractions give most
of the force. In the transverse plane, the force has a root-mean-square radius of $0.24\,\mathrm{fm}$ and points
opposite to the average shift of the polarized quarks.
\end{abstract}
\maketitle
\section{Introduction}
\label{sec:intro}

Quarks and gluons are confined inside hadrons, and the force that the color field exerts on a single quark cannot be
measured directly. Burkardt showed that deep inelastic scattering (DIS) gives access to an average of this
force~\cite{Burkardt:2008ps}. After the struck quark absorbs the virtual photon, it moves with nearly the speed of
light and leaves the target through the color field of the spectator quarks and gluons. In the rest frame of the
target, this quark moves along $-\hat z$, and the component $G^{+y}$ of the gluon field strength tensor is, up to a
sign, the $y$ component of the color Lorentz force $\bm E+\bm v\times\bm B$ on a charge with this velocity. The matrix
element of the quark--gluon--quark operator $\bar\psi\gamma^{+}g_{s}G^{+y}\psi$, with all fields at the same point,
therefore gives the average transverse force on the quark at the instant after it absorbs the photon. When the field
strength is integrated along the path of the struck quark and connected to the quark fields by Wilson lines, the
resulting correlator gives the transverse momentum that the quark receives from the final-state interactions~\cite{Burkardt:2008ps,Brodsky:2002cx}. This transverse momentum produces the Sivers
and Boer--Mulders asymmetries in semi-inclusive DIS~\cite{Boer:1997nt}.

Since the operator is local, the force is a twist-3 moment of a parton distribution, and two cases have to be
distinguished~\cite{Burkardt:2008ps}. The first is the force on an unpolarized quark in a transversely polarized
nucleon. It is given by the moment $d_{2}=3\int dx\,x^{2}[g_{2}(x)-g_{2}^{\rm WW}(x)]$ of the structure function
$g_{2}$, where $g_{2}^{\rm WW}$ is the Wandzura--Wilczek part of $g_{2}$. The integral of this force along the path of
the quark gives the Sivers shift, the average transverse momentum of these quarks.
This force has been determined in lattice QCD~\cite{Gockeler:2005vw,Burger:2021knd} and from the measured
$g_{2}$~\cite{SANE:2018pwx}, and the twist-3 distributions that determine $d_{2}$ have been extracted in global
analyses~\cite{Vladimirov:2025qrh,Portela:2026wwn}. It has also been calculated in basis light-front quantization (BLFQ)~\cite{Zhang:2026cig} and in the instanton liquid
model~\cite{Liu:2025ypg}, and its distribution in the transverse plane of the proton has been obtained in lattice
QCD~\cite{Crawford:2024wzx}. The second case is the force on a transversely polarized quark in an unpolarized or
spin-zero hadron. It is proportional to the $x^{2}$ moment of the genuine twist-3 part $\tilde e(x)$ of the chiral-odd
distribution $e(x)$~\cite{Jaffe:1991ra,Efremov:2002qh,Burkardt:2008ps}, and its integral along the path gives the
Boer--Mulders shift~\cite{Boer:1997nt}. For the pion, which has spin zero, the average force on an unpolarized quark
vanishes~\cite{Liu:2025ypg}, and a net transverse force appears only for a transversely polarized quark.

Through the QCD equation of motion, $e(x)$ can be written as the sum of a $\delta(x)$ term, a term proportional to the quark
mass, and the genuine twist-3 part $\tilde e(x)$~\cite{Efremov:2002qh,Burkardt:2001iy,Aslan:2018tff}. For the nucleon,
$e(x)$ enters the beam-spin asymmetry of dihadron production in semi-inclusive DIS. This asymmetry has been measured by
CLAS12~\cite{Hayward:2021psm}, and $e(x)$ has been extracted from CLAS data~\cite{Courtoy:2022kca}. In the pion, transversely polarized quarks exhibit a sideways distortion in impact-parameter
space~\cite{Diehl:2005jf,QCDSF:2007ifr}. In the chromodynamic lensing picture~\cite{Burkardt:2003uw}, attractive
final-state interactions can convert this spatial distortion into a transverse momentum asymmetry. The corresponding
Boer--Mulders function contributes to the $\cos2\phi$ asymmetry in pion-induced Drell--Yan
production~\cite{NA10:1986fgk,E615:1989bda,Boer:1999mm,Engelhardt:2015xja}. These observations motivate an
investigation of the instantaneous transverse color force on a transversely polarized quark in the pion.

The genuine twist-3 part $\tilde e(x)$ is a quark--gluon--quark correlation. In the light-cone quark model with only
the valence sector, $e(x)$ of the pion and kaon has been calculated together with the other T-even transverse-momentum-dependent
distributions up to twist 4~\cite{Puhan:2023ekt}. In the light-front Fock expansion, $\tilde e(x)$ connects
two Fock sectors that differ by one gluon, so it vanishes for a pion made only of a quark--antiquark pair, and a dynamical gluon
is needed in the pion state. Light-front wave functions of the pion with one dynamical gluon have been obtained in
BLFQ~\cite{Lan:2021wok,Lan:2024ais,Lan:2025qio}, and the twist-3 distributions of the pion have been calculated in this
approach~\cite{Zhu:2023lst}. Recently, $\tilde e(x)$ of the pion has also been obtained from the
Dyson--Schwinger equations (DSE)~\cite{Shi:2026wca,Xing:2026gte}. The force on a transversely polarized quark has so
far been calculated only for the proton, in BLFQ~\cite{Zhang:2026wmn}.

In this work, we have calculated the transverse color force on a transversely polarized $u$ quark in $\pi^{+}$. We have used the light-cone quark model with one dynamical gluon of our previous work~\cite{Puhan:2026fma}. In this model, the pion
state contains the valence $|q\bar q\rangle$ sector and a $|q\bar qg\rangle$ sector. The gluon is emitted and absorbed
by the valence quark and antiquark, and the $|q\bar qg\rangle$ wave function is obtained from the valence wave function
through the quark--gluon vertex of light-front QCD, with the gluon mass and the vertex mass as the only additional
parameters. The genuine twist-3 part of $e(x)$ is then the overlap of the two sectors, in which the gluon of the $|q\bar qg\rangle$ sector is absorbed by the struck quark. From this
overlap, we have obtained the force, its distribution in the momentum fraction $x$ of the quark, its scale dependence,
and its distribution in the transverse plane.

The paper is arranged as follows. In Sec.~\ref{sec:method}, we present the light-cone quark model with one dynamical
gluon and the twist-3 distribution $e(x)$ in this model, and we calculate the transverse force, its scale dependence,
and its distribution in the transverse plane. The results are discussed in Sec.~\ref{sec:results}, and we summarize our work in Sec.~\ref{sec:conclusion}. The tensor
decomposition of the off-forward matrix element is given in Appendix~\ref{app:tensor}.

\section{Methodology}
\label{sec:method}

\subsection{Light-cone quark model with one dynamical gluon}
\label{sec:model}

In the light-front Fock expansion, the pion state is a sum of sectors with different numbers of
partons~\cite{Brodsky:1997de}. We keep the valence $|q\bar q\rangle$ sector and the $|q\bar qg\rangle$ sector with one dynamical gluon and
write the pion state as
\begin{equation}
  |\pi\rangle=\sqrt{\mathcal N}\,\big(|q\bar q\rangle+g_{s}\,|q\bar qg\rangle\big),\qquad \mathcal N=\frac{1}{1+g_{s}^{2}\widehat P_{3}} ,
  \label{eq:state}
\end{equation}
where $|q\bar q\rangle$ and $|q\bar qg\rangle$ denote the two sectors together with their wave functions,
$\widehat P_{3}$ is the squared norm of the $|q\bar qg\rangle$ sector at $g_{s}=1$, and $\mathcal N$ normalizes the state. The
weight of the $|q\bar qg\rangle$ sector is set by the strong coupling $g_{s}$ at the model scale.

For the $|q\bar q\rangle$ sector, we use the Brodsky--Huang--Lepage form~\cite{Brodsky:1981jv} with the Melosh--Wigner
rotation~\cite{Melosh:1974cu}, as in our earlier calculations of meson distributions and form factors in the light-cone
quark model~\cite{Puhan:2023ekt,Puhan:2025pfs,Puhan:2026ppv},
\begin{equation}
  \Psi_{2}^{s_{q}s_{\bar q}}(x,\kperp)=\frac{\varphi(x,\kperp)}{\sqrt{2(\kperp^{2}+\widetilde M^{2})}}
  \begin{pmatrix}-k^{L}&\widetilde M\\ -\widetilde M&-k^{R}\end{pmatrix}_{s_{q}s_{\bar q}} ,
  \label{eq:psi2}
\end{equation}
where $x$ and $\kperp$ are the longitudinal momentum fraction and transverse momentum of the quark, the rows are
\mbox{$s_{q}={\uparrow},{\downarrow}$}, the columns are \mbox{$s_{\bar q}={\uparrow},{\downarrow}$}, $k^{R,L}=k^{x}\pm ik^{y}$, and
$\widetilde M=(1-x)m_{q}+x\,m_{\bar q}$. The radial part is a Gaussian in the invariant mass of the pair,
\begin{equation}
  \varphi(x,\kperp)=\frac{A}{\sqrt{2x(1-x)}}\,
  \exp\Big[\frac{m_{q}^{2}+m_{\bar q}^{2}}{4\beta^{2}}-\frac{\mathcal M_{0,2}^{2}}{8\beta^{2}}\Big],
  \label{eq:phi}
\end{equation}
where $\mathcal M_{0,2}^{2}=(\kperp^{2}+m_{q}^{2})/x+(\kperp^{2}+m_{\bar q}^{2})/(1-x)$, $m_{q}=m_{\bar q}$ is the
constituent quark mass, $\beta$ is the harmonic scale, and $A$ normalizes $\Psi_{2}$ to unity.

The $|q\bar qg\rangle$ sector is generated from the $|q\bar q\rangle$ sector through the
light-front eigenvalue equation at first order in the coupling~\cite{Lepage:1980fj,Brodsky:1997de},
\begin{equation}
\begin{split}
  \Psi_{3}^{s_{q}s_{\bar q}\lambda}=\frac{\sqrt2\,g_{s}\sqrt{C_{F}}}{M_{\pi}^{2}-\mathcal M_{0,3}^{2}}
  \Big[&\frac{\mathcal D_{1}}{\sqrt{x_{q}x_{g}x_{1}}}\sum_{s_{1}}W_{\lambda}^{(s_{q},s_{1})}
  \Psi_{2}^{s_{1}s_{\bar q}}(x_{1},\bm k_{1\perp})\\
  &-\frac{\mathcal D_{2}}{\sqrt{x_{\bar q}x_{g}\bar x_{1}}}
  \sum_{\bar s_{1}}\overline W_{\lambda}^{(\bar s_{1},s_{\bar q})}\Psi_{2}^{s_{q}\bar s_{1}}(x_{q},\bm k_{q\perp})\Big] ,
\end{split}
  \label{eq:psi3}
\end{equation}
where $x_{a}$ and $\bm k_{a\perp}$ ($a=q,\bar q,g$) are the momentum fractions and transverse momenta of the three
partons, $\lambda$ is the gluon helicity, and $C_{F}=4/3$ is the color factor. The first term is the emission of the
gluon by the quark, which has momentum fraction $x_{1}=x_{q}+x_{g}$, transverse momentum
$\bm k_{1\perp}=\bm k_{q\perp}+\bm k_{g\perp}$, and helicity $s_{1}$ before the emission. The second term is the
emission by the antiquark, which has momentum fraction $\bar x_{1}=x_{\bar q}+x_{g}$ and helicity $\bar s_{1}$ before
the emission. Through the vertex, the momentum fraction $x_{g}$ and the helicity $\lambda=\pm1$ of the gluon
are correlated with the momenta and helicities of the quark and antiquark. In each
term, the wave function $\Psi_{2}$ of the pair before the emission is multiplied by the
quark--gluon vertex and divided by the energy denominator $M_{\pi}^{2}-\mathcal M_{0,3}^{2}$, where
$\mathcal M_{0,3}^{2}=\sum_{a}(\bm k_{a\perp}^{2}+m_{a}^{2})/x_{a}$ is the squared invariant mass of the three
free partons and $m_{g}$ is the gluon mass. The energy denominator suppresses three-parton configurations with large invariant mass. The
vertices $W_{\lambda}=\bar u\,\slashed\epsilon^{*}_{\lambda}u/\sqrt2$ and
$\overline W_{\lambda}=\bar v\,\slashed\epsilon^{*}_{\lambda}v/\sqrt2$ are calculated with the Lepage--Brodsky
spinors~\cite{Lepage:1980fj}. In their helicity-flip parts, the constituent quark mass is replaced by the vertex mass
$m_{f}$, an effective parameter for the nonperturbative strength of the helicity-flip amplitude~\cite{Puhan:2026fma}. The factors $\mathcal D_{i}=\exp[-(\mathcal M_{0,3}^{2}-\mathcal M_{0,2}^{2}(i))/8\beta^{2}]$ change the Gaussian of the parent pair
into a Gaussian in $\mathcal M_{0,3}$, where $\mathcal M_{0,2}(i)$ is the invariant mass of the quark--antiquark pair
before the emission. Without these factors, $|\Psi_{3}|^{2}$ behaves as $1/x_{g}$ at small $x_{g}$, and the norm
of the $|q\bar qg\rangle$ sector diverges logarithmically. The factors $\mathcal D_{i}$ suppress this soft-gluon region and
make the $|q\bar qg\rangle$ wave function normalizable~\cite{Puhan:2026fma}. We define $\widehat\Psi_{3}=\Psi_{3}/g_{s}$, so that the coupling appears explicitly in Eq.~\eqref{eq:state}. The full
vertex functions and our conventions are given in Ref.~\cite{Puhan:2026fma}. The parameters, listed in
Table~\ref{tab:params}, are taken from the same work, and none is adjusted here.

\begin{table}[ht]
    \centering
    \renewcommand{\arraystretch}{1.3}
\begin{tabular}{|c|c|c|c|c|c|}
\hline
$m_{q}=m_{\bar q}$ & $\beta$ & $m_{g}$ & $m_{f}$ & $g_{s}$ & $\mu_{0}$\\
\hline
$0.304$ & $0.463$ & $0.55$ & $7.00$ & $3.165$ & $0.593$\\
\hline
\end{tabular}
\caption{Model parameters of Ref.~\cite{Puhan:2026fma}. Here $m_{g}$ is the gluon mass, $m_{f}$ the vertex mass, and
$\mu_{0}$ the model scale, all in GeV. The coupling $g_{s}$ is fixed by $g_{s}^{2}/4\pi=\alpha_{s}(\mu_{0})$.}
\label{tab:params}
\end{table}

\subsection{Twist-3 distribution \texorpdfstring{$e(x)$}{e(x)}}
\label{sec:ex}

We use the light-front components $v^{\pm}=v^{0}\pm v^{3}$ and the light-cone gauge $A^{+}=0$, in which the straight
lightlike gauge link of the collinear correlator is unity. The chiral-odd twist-3 distribution of a spin-zero hadron of mass $M_{\pi}$
and momentum $P$ is defined as~\cite{Jaffe:1991ra,Efremov:2002qh}
\begin{equation}
  e(x)=\frac{P^{+}}{2M_{\pi}}\int\frac{dz^{-}}{4\pi}\,e^{ixP^{+}z^{-}/2}
  \big\langle P\big|\bar\psi\big(-\tfrac{z}{2}\big)\psi\big(\tfrac{z}{2}\big)\big|P\big\rangle
  \Big|_{z^{+}=0,\,\bm z_{\perp}=0} .
  \label{eq:edef}
\end{equation}
We consider the $u$ quark in $\pi^{+}$. In QCD, $e(x)$ has support $-1\le x\le1$, and the region $x<0$ describes
$\bar u$ antiquarks, with $e^{\bar u}(x)=e^{u}(-x)$ for $x>0$~\cite{Efremov:2002qh}. The $x^{2}$ moment therefore adds
the $u$ and $\bar u$ contributions. Both Fock sectors of the $\pi^{+}$ in Sec.~\ref{sec:model} contain one $u$ and no
$\bar u$, so after weighting by $x$ or $x^{2}$, the integrals over $x$ in our model run over $0<x\le1$.
With the projectors $\Lambda_{\pm}=\tfrac12\gamma^{0}\gamma^{\pm}$, the quark field is split into
$\psi_{\pm}=\Lambda_{\pm}\psi$, and $\bar\psi\psi=\bar\psi_{+}\psi_{-}+\bar\psi_{-}\psi_{+}$. Only $\psi_{+}$ is an
independent field. The component $\psi_{-}$ follows from the Dirac equation with the covariant derivative
$D_{\mu}=\partial_{\mu}+ig_{s}A_{\mu}$,
\begin{equation}
  \psi_{-}=\frac{\gamma^{+}}{2i\partial^{+}}\big[i\gamma^{j}_{\perp}(\partial^{j}+ig_{s}A^{j})+m\big]\psi_{+} ,
  \label{eq:constraint}
\end{equation}
where $m$ is the current quark mass and the index $j$ runs over the transverse directions $x$ and $y$. When Eq.~\eqref{eq:constraint}
is substituted into Eq.~\eqref{eq:edef}, $e(x)$ splits into a term proportional to the quark mass, a term with the transverse
derivative, which vanishes for a spin-zero hadron, and the genuine twist-3
part~\cite{Jaffe:1991ra,Efremov:2002qh,Burkardt:2001iy}. The $\delta(x)$ term of $e(x)$~\cite{Burkardt:2001iy,Aslan:2018tff}
drops out after multiplication by $x$, and we obtain
\begin{equation}
  x\,e(x)=\frac{m_{q}}{M_{\pi}}\,f_{1}(x)+x\,\tilde e(x),
  \label{eq:eom}
\end{equation}
where $f_{1}(x)$ is the unpolarized quark distribution. In QCD, the mass in the first term is the current quark mass
$m$ of Eq.~\eqref{eq:constraint}. In the model, the quark carries the constituent mass $m_{q}$, and we use it in this
term. The genuine twist-3 part is the quark--gluon--quark correlator
\begin{equation}
  \tilde e(x)=\frac{ig_{s}}{4xM_{\pi}}\int\frac{dz^{-}}{4\pi}\,e^{ixP^{+}z^{-}/2}
  \big\langle P\big|\bar\psi_{+}\big(-\tfrac{z}{2}\big)\,\sigma^{j+}
  \big[A_{j}\big(\tfrac{z}{2}\big)-A_{j}\big(-\tfrac{z}{2}\big)\big]\,\psi_{+}\big(\tfrac{z}{2}\big)\big|P\big\rangle .
  \label{eq:etcorr}
\end{equation}
Integrating $x\,\tilde e(x)$ over $-1\le x\le1$ turns Eq.~\eqref{eq:etcorr} into a local operator in which the two gluon
fields cancel, so the first moment vanishes~\cite{Efremov:2002qh,Mukherjee:2009uy},
\begin{equation}
  \int_{-1}^{1}dx\,x\,\tilde e(x)=0 .
  \label{eq:sumrule}
\end{equation}

In the model of Sec.~\ref{sec:model}, the field $A_{j}$ in Eq.~\eqref{eq:etcorr} changes the number of gluons by one, so
$\tilde e(x)$ comes from the overlap of the $|q\bar q\rangle$ and $|q\bar qg\rangle$ sectors. In this matrix element,
$\psi_{+}$ removes the quark of the $|q\bar qg\rangle$ sector, $A_{j}$ removes the gluon, and $\bar\psi_{+}$ creates the
quark of the $|q\bar q\rangle$ sector, while the antiquark is a spectator. The gluon of the $|q\bar qg\rangle$ sector is
therefore absorbed by the struck quark. The gluon field at $z/2$ gives $\delta(x-x_{q}-x_{g})$, and the gluon field at
$-z/2$ gives $\delta(x-x_{q})$. After the complex-conjugate term is added, only the imaginary part of the overlap
remains, and we obtain
\begin{equation}
  \tilde e(x)=-\frac{g_{s}^{2}\,\mathcal N}{2xM_{\pi}}\int[d\mu_{3}]\,\mathrm{Im}\,Z\,
  \big[\delta(x-x_{q})-\delta(x-x_{q}-x_{g})\big],
  \label{eq:etilde}
\end{equation}
\begin{equation}
  Z=\sqrt{C_{F}}\sum_{s_{1}s_{q}s_{\bar q}\lambda}
  \Psi_{2}^{s_{1}s_{\bar q}\,*}(x_{1},\bm k_{1\perp})\,
  \widehat\Psi_{3}^{s_{q}s_{\bar q}\lambda}\,
  \frac{\bar u_{s_{1}}(p_{1})\,\sigma^{j+}u_{s_{q}}(p_{q})}{2P^{+}\sqrt{x_{1}x_{q}}}\,
  \epsilon^{j}_{\lambda}\,\frac{2}{\sqrt{x_{g}}} ,
  \label{eq:Z}
\end{equation}
with $[d\mu_{3}]=dx_{q}\,dx_{g}\,d^{2}\bm k_{q\perp}d^{2}\bm k_{g\perp}/(16\pi^{3})^{2}$. Here $p_{q}$ is the momentum of
the quark in the $|q\bar qg\rangle$ sector and $p_{1}$ that of the quark in the $|q\bar q\rangle$ sector. With
$p_{a}^{+}=x_{a}P^{+}$, the reduced spinor product in Eq.~\eqref{eq:Z} flips the quark helicity and does not depend on
the momenta. It equals $+i$ for $\sigma^{x+}$ with
$s_{1}={\uparrow}$, $-i$ for $\sigma^{x+}$ with $s_{1}={\downarrow}$, and $1$ for $\sigma^{y+}$. The gluon polarization vectors are
$\epsilon^{j}_{\pm}=\mp(1,\pm i)/\sqrt2$.

In the first term of Eq.~\eqref{eq:etilde}, the struck quark carries the momentum
fraction $x_{q}$ of the quark in the $|q\bar qg\rangle$ sector. In the second, it carries $x_{q}+x_{g}$, the momentum
fraction of the quark in the $|q\bar q\rangle$ sector, which equals the combined momentum fraction of the quark and the
gluon in the $|q\bar qg\rangle$ sector. The two terms have opposite signs, and the second one always lies at larger
$x$. When Eq.~\eqref{eq:etilde} is multiplied by $x$ and integrated, the two terms cancel, in agreement with
Eq.~\eqref{eq:sumrule}.

As a check, we have applied Eq.~\eqref{eq:etilde} to a quark dressed with one gluon, for which one-loop QCD
gives~\cite{Burkardt:2001iy,Mukherjee:2009uy}
\begin{equation}
  x\,\tilde e(x)=\frac{\alpha_{s}}{2\pi}\,C_{F}\ln\frac{Q^{2}}{\mu^{2}}
  \Big[\frac{x}{2}\,\delta(1-x)-(1-x)\Big] ,
  \label{eq:dressed}
\end{equation}
where $Q$ and $\mu$ are the upper and lower cutoffs on the transverse momentum of the gluon. Our overlap formula
reproduces the coefficient of $\ln Q^{2}$ for $0<x<1$. The term at $x=1$ comes from the second
delta function, since $x_{q}+x_{g}=1$ for the dressed quark, and its weight $\tfrac12$ is the one required by
Eq.~\eqref{eq:sumrule}.

\subsection{Transverse color force}
\label{sec:force}

Following Burkardt~\cite{Burkardt:2008ps}, the average transverse force along $\hat\jmath$ on a quark with transverse
polarization $\bm s$, just after it absorbs the virtual photon, is
\begin{equation}
  F^{j}=-\frac{1}{2P^{+}}\,\Big\langle P\Big|\tfrac12\bar\psi\,(\gamma^{+}+c^{i}\sigma^{+i})\,
  g_{s}G^{+j}\psi\Big|P\Big\rangle ,
  \label{eq:fop}
\end{equation}
with $\bm c=(s^{y},-s^{x})$~\cite{Burkardt:2008ps,Aslan:2019jis,Zhang:2026wmn}. The operator
$\tfrac12\bar\psi(\gamma^{+}+c^{i}\sigma^{+i})\psi$ counts the quarks polarized along $\bm s$, and $-g_{s}G^{+j}$ is the
$j$ component of the color Lorentz force on a quark that moves along $-\hat z$. For a spin-zero hadron,
the forward matrix element of the $\gamma^{+}$ term vanishes, and only the chiral-odd $\sigma^{+i}$ term remains. To
express this term through $\tilde e(x)$, we multiply Eq.~\eqref{eq:etcorr} by $x^{2}$ and integrate over $x$. This
turns the difference of the two gluon fields into a local derivative with respect to $z^{-}$. With $\partial^{+}=2\partial/\partial z^{-}$
and $A_{i}=-A^{i}$, this derivative is $-G^{+i}/2$ in the light-cone gauge, and the $x^{2}$ moment
$e_{2}=\int_{-1}^{1}dx\,x^{2}\,\tilde e(x)$ is given by the local matrix element~\cite{Burkardt:2008ps}
\begin{equation}
  4M_{\pi}P^{+}P^{+}e_{2}=-g_{s}\sum_{i=x,y}\langle P|\bar\psi\,\sigma^{+i}G^{+i}\psi|P\rangle .
  \label{eq:local}
\end{equation}
For a quark polarized along $+\hat x$, $\bm c=(0,-1)$. In the rest frame of the pion, $P^{+}=P^{0}+P^{3}=M_{\pi}$, and
Eqs.~\eqref{eq:fop} and \eqref{eq:local} give
\begin{equation}
  F^{y}=-\frac{M_{\pi}^{2}}{2}\,e_{2},\qquad F^{y}(x)=-\frac{M_{\pi}^{2}}{2}\,x^{2}\,\tilde e(x),
  \label{eq:force}
\end{equation}
where the force density $F^{y}(x)$ gives the contribution of quarks with momentum fraction $x$ and integrates to
$F^{y}$. All forces are given in $\mathrm{MeV/fm}$.

In our model, the $x^{2}$ moment follows from Eq.~\eqref{eq:etilde},
\begin{equation}
  e_{2}=\frac{g_{s}^{2}\,\mathcal N}{2M_{\pi}}\int[d\mu_{3}]\,x_{g}\,\mathrm{Im}\,Z .
  \label{eq:e2}
\end{equation}
The weight $x_{g}$, the momentum fraction of the gluon absorbed by the struck quark, is the difference between the
momentum fractions of the struck quark in the two terms of Eq.~\eqref{eq:etilde}. Without the $|q\bar qg\rangle$
sector, $e_{2}$ and the force vanish.

The force is calculated at the model scale $\mu_{0}$. To obtain it at higher scales, we evolve $e_{2}$ in QCD. For
general $n$, the moments $e_{n}=\int_{-1}^{1}dx\,x^{n}\tilde e(x)$ mix with other quark--gluon--quark operators and evolve
multiplicatively only in the limit of a large number of colors $N_{c}$~\cite{Balitsky:1996uh,Koike:1996bs}. For $n=2$, only the local operator of
Eq.~\eqref{eq:local} contributes, and $e_{2}$ evolves multiplicatively for any $N_{c}$~\cite{Koike:1996bs},
\begin{equation}
  e_{2}(Q^{2})=e_{2}(\mu_{0}^{2})\prod_{k}\left[\frac{\alpha_{s}(\mu_{k})}{\alpha_{s}(\mu_{k-1})}\right]^{\gamma_{2}/\beta_{0}^{(k)}},
  \label{eq:evol}
\end{equation}
where the scales $\mu_{k}$ are $\mu_{0}$, the flavor thresholds between $\mu_{0}$ and $Q$, and $Q$ itself, and
$\beta_{0}^{(k)}=11-2N_{f}/3$, with $N_{f}$ the number of flavors between $\mu_{k-1}$ and $\mu_{k}$. We neglect the
mixing with operators proportional to the current quark mass. In this chiral limit, the one-loop anomalous dimension is
$\gamma_{2}=55/9$~\cite{Koike:1996bs}, close to the value $6.5$ obtained at large $N_{c}$~\cite{Balitsky:1996uh}. With
the one-loop anomalous dimension, Eq.~\eqref{eq:evol} has leading-order accuracy. We use the two-loop running coupling
of Ref.~\cite{Puhan:2026fma} with $\alpha_{s}(M_{Z})=0.118$, which gives $\alpha_{s}(\mu_{0})=0.797$. The scales of
Table~\ref{tab:evol} lie below the bottom threshold, so $N_{f}$ changes only at the charm threshold
$m_{c}=1.27\GeV$.

To find where the force acts in the transverse plane, we take a momentum transfer $\bm\Delta_{\perp}$ at zero skewness. The initial and final pion momenta are $p=P-\Delta/2$
and $p'=P+\Delta/2$, with $\bm P_{\perp}=0$ and $t=-\bm\Delta_{\perp}^{2}$. The correlator of Eq.~\eqref{eq:etcorr}
between these states defines the twist-3 generalized parton distribution (GPD) $\tilde e(x,t)$, with
$\tilde e(x,0)=\tilde e(x)$. It is the genuine twist-3 part of the scalar GPD, whose $x$ integral gives the scalar form
factor of the pion~\cite{Puhan:2025pfs}. Its distribution in the transverse plane is
\begin{equation}
  \tilde e(x,\bm b_{\perp})=\int\frac{d^{2}\bm\Delta_{\perp}}{(2\pi)^{2}}\,e^{-i\bm b_{\perp}\cdot\bm\Delta_{\perp}}\,
  \tilde e(x,t) .
  \label{eq:etb}
\end{equation}
The first moment $\int dx\,x\,\tilde e(x,t)$ vanishes for every $t$, for the same reason as Eq.~\eqref{eq:sumrule}. The
$x^{2}$ moment becomes a tensor, with the index $i$ from the quark operator and the index $j$ from the gluon field
strength,
\begin{equation}
  4M_{\pi}P^{+}P^{+}e_{2}^{ij}(\bm\Delta_{\perp})=-g_{s}\langle p'|\bar\psi\,\sigma^{+i}G^{+j}\psi|p\rangle ,
  \label{eq:localij}
\end{equation}
where $i$ and $j$ are not summed. For a spin-zero hadron, Lorentz covariance, parity, hermiticity, and time reversal fix
this tensor up to two real form factors, as shown in Appendix~\ref{app:tensor},
\begin{equation}
  e_{2}^{ij}(\bm\Delta_{\perp})=\tfrac12\,\delta^{ij}\,\Phi_{A}(t)
  +\big(\Delta^{i}\Delta^{j}-\tfrac12\,\delta^{ij}\bm\Delta_{\perp}^{2}\big)\,\Phi_{Q}(t).
  \label{eq:e2ij}
\end{equation}
The monopole form factor is $\Phi_{A}(t)=\int dx\,x^{2}\,\tilde e(x,t)$, with $\Phi_{A}(0)=e_{2}$, and $\Phi_{Q}(t)$ is
the quadrupole form factor. In our model, the same steps as for Eq.~\eqref{eq:e2} give
\begin{equation}
\begin{split}
  e_{2}^{ij}(\bm\Delta_{\perp})&=\frac{g_{s}^{2}\,\mathcal N}{2M_{\pi}}\int[d\mu_{3}]\,x_{g}\,H^{ij}(\bm\Delta_{\perp}),\\
  H^{ij}(\bm\Delta_{\perp})&=\frac{1}{2i}\Big[Z^{ij}(\bm\Delta_{\perp})-Z^{ij}(-\bm\Delta_{\perp})^{*}\Big],
\end{split}
  \label{eq:e2ijlfwf}
\end{equation}
where $Z^{ij}$ is obtained from Eq.~\eqref{eq:Z} by replacing $\sigma^{j+}$ with $\sigma^{i+}$, dropping the sum over
$j$, and taking $\Psi_{2}$ in the final pion and $\widehat\Psi_{3}$ in the initial pion. With $\widehat\Psi_{3}$ at the
momenta of Eq.~\eqref{eq:Z}, $\Psi_{2}$ is evaluated at $\bm k_{1\perp}+(1-x_{1})\bm\Delta_{\perp}$, since the struck
quark absorbs the momentum transfer. The
second term of $H^{ij}$ is the contribution with the $|q\bar qg\rangle$ sector in the final pion. At
$\bm\Delta_{\perp}=0$, $H^{xx}+H^{yy}=\mathrm{Im}\,Z$, and replacing $\mathrm{Im}\,Z$ by $H^{xx}+H^{yy}$ in
Eq.~\eqref{eq:etilde} gives $\tilde e(x,t)$.

From Eqs.~\eqref{eq:fop} and \eqref{eq:localij}, the force on a quark with polarization $\bm s$ and its distribution in
the transverse plane are
\begin{equation}
\begin{split}
  F^{j}(\bm\Delta_{\perp})&=M_{\pi}^{2}\,c^{i}\,e_{2}^{ij}(\bm\Delta_{\perp}),\\
  F^{j}(\bm b_{\perp})&=\int\frac{d^{2}\bm\Delta_{\perp}}{(2\pi)^{2}}\,e^{-i\bm b_{\perp}\cdot\bm\Delta_{\perp}}\,
  F^{j}(\bm\Delta_{\perp}) .
\end{split}
  \label{eq:fb}
\end{equation}
For $\bm s=+\hat x$ and $\bm\Delta_{\perp}=0$, this reduces to Eq.~\eqref{eq:force}. The $\gamma^{+}$ term of
Eq.~\eqref{eq:fop} does not depend on $\bm s$ and is chiral even, so it is not part of $e(x)$. For a spin-zero hadron,
it vanishes at $\bm\Delta_{\perp}=0$ and gives a radial force on unpolarized quarks, which integrates to zero over the
plane. This radial force in the pion has been calculated in the instanton liquid model~\cite{Liu:2025ypg}.
Equation~\eqref{eq:fb} gives the spin-dependent part of the force density. With $\Delta_{\perp}=|\bm\Delta_{\perp}|$
and the Hankel transforms
$\mathcal H_{n}[f](b)=(1/2\pi)\int_{0}^{\infty}d\Delta_{\perp}\,\Delta_{\perp}J_{n}(b\Delta_{\perp})f(\Delta_{\perp})$, the
force on a
quark polarized along $+\hat x$ at impact parameter $\bm b_{\perp}$, with $b=|\bm b_{\perp}|$ and
$\hat{\bm b}=\bm b_{\perp}/b$, is
\begin{equation}
\begin{split}
  F^{x}(\bm b_{\perp})&=M_{\pi}^{2}\,\hat b^{x}\hat b^{y}\,\mathcal H_{2}[\Delta_{\perp}^{2}\Phi_{Q}](b),\\
  F^{y}(\bm b_{\perp})&=-\tfrac12M_{\pi}^{2}\,\mathcal H_{0}[\Phi_{A}](b)
  +M_{\pi}^{2}\big(\hat b^{y}\hat b^{y}-\tfrac12\big)\,\mathcal H_{2}[\Delta_{\perp}^{2}\Phi_{Q}](b) .
\end{split}
  \label{eq:fbxy}
\end{equation}
The quadrupole terms vanish after averaging over the direction of $\bm b_{\perp}$, so $F^{y}(\bm b_{\perp})$ integrates
to $F^{y}$ of Eq.~\eqref{eq:force}. We compare the force with the density of quarks polarized along
$\bm s$~\cite{Diehl:2005jf},
\begin{equation}
  \rho(\bm b_{\perp},\bm s)=\frac12\Big[q(\bm b_{\perp})
  -\frac{\epsilon^{ij}s^{i}b^{j}}{M_{\pi}}\,\frac{\partial E_{T}(\bm b_{\perp}^{2})}{\partial\bm b_{\perp}^{2}}\Big],
  \label{eq:rho}
\end{equation}
where $\epsilon^{xy}=1$, and $q$ and $E_{T}$ are the $x$-integrated unpolarized and chiral-odd GPDs, that is, the
vector and tensor form factors of the pion~\cite{QCDSF:2007ifr,Puhan:2025pfs}. We calculate them with the same wave
functions and transform them to the transverse plane as in Eq.~\eqref{eq:etb}. Since the transforms are linear, Eq.~\eqref{eq:sumrule}
holds at every $\bm b_{\perp}$, and the $x^{2}$ moment of $\tilde e(x,\bm b_{\perp})$ is the transform of $\Phi_{A}$.

\section{Results}
\label{sec:results}

\begin{figure*}[ht]
    \centering
    \begin{minipage}[c]{0.98\textwidth}
        (a)\includegraphics[width=7cm]{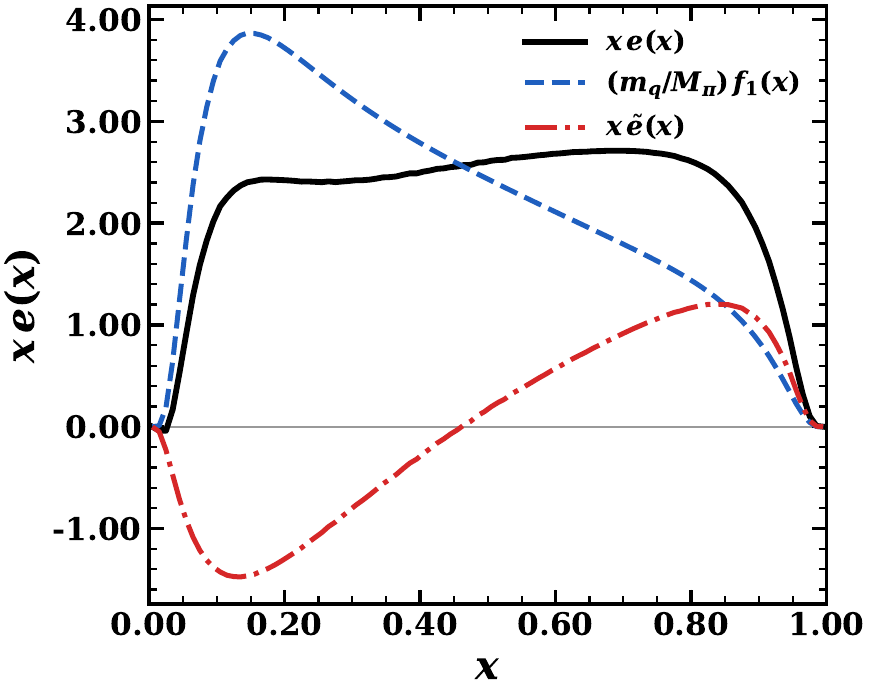}
        \hspace{0.03cm}
        (b)\includegraphics[width=7cm]{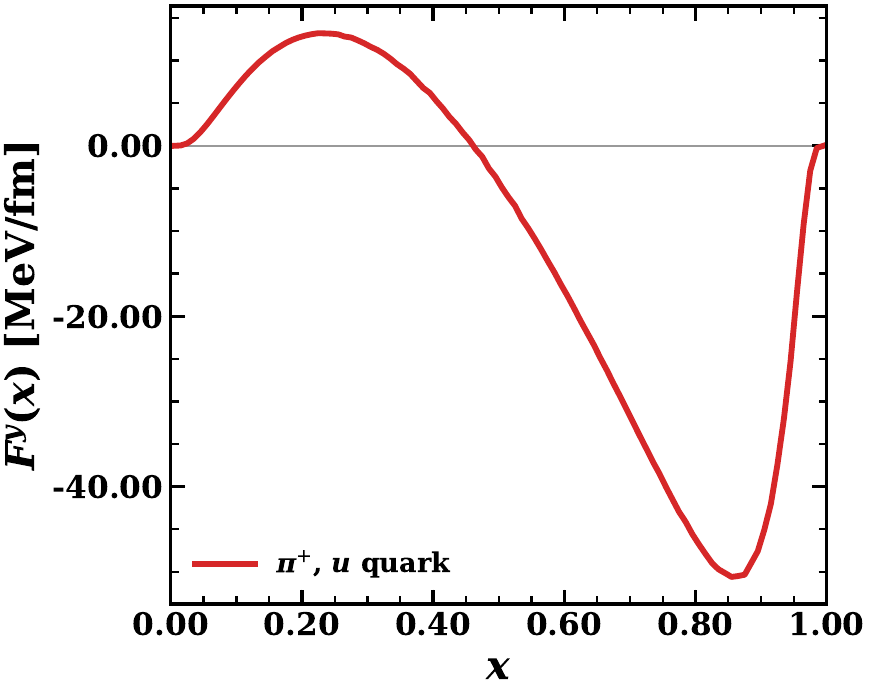}
    \end{minipage}
\caption{(a) Twist-3 distribution $x\,e(x)$ of the pion at the model scale (solid), the quark-mass term
$(m_{q}/M_{\pi})f_{1}(x)$ (dashed), and the genuine twist-3 part $x\,\tilde e(x)$ (dash-dotted). (b) Force density
$F^{y}(x)$ on a quark polarized along $+\hat x$, Eq.~\eqref{eq:force}.}
\label{fig:burkardt}
\end{figure*}

In Fig.~\ref{fig:burkardt}(a), we present $x\,e(x)$ of the pion at the model scale, together with the mass term
$(m_{q}/M_{\pi})f_{1}(x)$ and the genuine twist-3 part $x\,\tilde e(x)$. The mass term is the largest contribution, since the
constituent quark mass is larger than the pion mass. Because of Eq.~\eqref{eq:sumrule}, it gives the whole first
moment, $\int dx\,x\,e(x)=m_{q}/M_{\pi}=2.178$. The genuine twist-3 part is negative below $x=0.46$ and positive above, with a
minimum of $-1.48$ at $x\simeq0.135$ and a maximum of $1.21$ at $x\simeq0.835$. This shape follows from the two terms
of Eq.~\eqref{eq:etilde}. The integral of $x_{g}\,\mathrm{Im}\,Z$ in Eq.~\eqref{eq:e2} is positive, and in our
calculation the first term gives negative strength at the momentum fraction $x_{q}$ of the quark in the
$|q\bar qg\rangle$ sector, while the second gives positive strength at the larger momentum fraction $x_{q}+x_{g}$. The one-loop result for the dressed quark,
Eq.~\eqref{eq:dressed}, has the same pattern, with the positive strength at $x=1$.

At the model scale, we obtain
\begin{equation}
  e_{2}=0.2188,\qquad
  F^{y}=-10.80\MeVfm ,
  \label{eq:result}
\end{equation}
so a quark polarized along $+\hat x$ is pushed toward $-\hat y$. The force density in Fig.~\ref{fig:burkardt}(b)
changes sign with $\tilde e(x)$. Quarks with small $x$ are pushed toward $+\hat y$, with a maximum of $13.2\MeVfm$ at
$x\simeq0.225$, and quarks with large $x$ are pushed toward $-\hat y$, with a minimum of $-50.6\MeVfm$ at
$x\simeq0.855$.
The weight $x^{2}$ in Eq.~\eqref{eq:force} makes the quarks with large $x$ dominate the total force.

The same form of $x\,\tilde e(x)$, negative at small $x$ and positive at large $x$ with one node, is found in the
rainbow-ladder DSE calculations~\cite{Shi:2026wca,Xing:2026gte}. Without the Wilson line, Ref.~\cite{Xing:2026gte} finds
the node at $x=0.467$, a minimum of $-1.35$ at $x=0.16$, and a maximum of $1.38$ at $x=0.80$, close to our values. The
$x^{2}$ moments are also similar, $0.288$ in Ref.~\cite{Xing:2026gte} and $0.261$ at $\mu_{0}=0.63\GeV$ in
Ref.~\cite{Shi:2026wca}, compared with our $0.219$ at $\mu_{0}=0.593\GeV$. These DSE results, however, do not satisfy
Eq.~\eqref{eq:sumrule} with the QCD mass term. Without the Wilson line, Ref.~\cite{Xing:2026gte} obtains
$\int dx\,x\,\tilde e(x)=0.075$ instead of zero, and Ref.~\cite{Shi:2026wca} restores Eq.~\eqref{eq:sumrule} by taking
a mass term $0.113\,f_{1}(x)$ instead of $(m/M_{\pi})f_{1}(x)$. When the first-order Wilson line is included in
Ref.~\cite{Xing:2026gte}, Eq.~\eqref{eq:sumrule} holds, the node moves to $x=0.447$, and the $x^{2}$ moment rises to
$0.506$, a value that the authors describe as indicative, since higher orders of the Wilson line also contribute to it.
The BLFQ result for $\tilde e(x)$~\cite{Zhu:2023lst} has the opposite sign.

The only other calculation of the force on a transversely polarized quark, for the proton in
BLFQ~\cite{Zhang:2026wmn}, uses the same relation as Ref.~\cite{Burkardt:2008ps}, $F^{y}=-(M_{N}^{2}/2)e_{2}$ with the nucleon mass $M_{N}$. It gives
positive $e_{2}^{u}$ and $e_{2}^{d}$, so in both hadrons a quark polarized along $+\hat x$ is pushed toward $-\hat y$.

\begin{table}[ht]
    \centering
    \renewcommand{\arraystretch}{1.3}
\setlength{\tabcolsep}{6pt}
\begin{tabular}{|c|c|c|c|c|c|c|c|}
\hline
$Q^{2}$ $[\mathrm{GeV}^{2}]$ & $\mu_{0}^{2}$ & 1.00 & 2.00 & 4.00 & 5.00 & 10.00 & 16.00\\
\hline
$e_{2}$ & 0.2188 & 0.1471 & 0.1252 & 0.1104 & 0.1065 & 0.0963 & 0.0907\\
\hline
$F^{y}$ $[\mathrm{MeV/fm}]$ & $-10.80$ & $-7.26$ & $-6.18$ & $-5.45$ & $-5.26$ & $-4.76$ & $-4.48$\\
\hline
\end{tabular}
\caption{Moment $e_{2}$ and transverse force $F^{y}$ on a quark polarized along $+\hat x$ in the pion versus $Q^{2}$,
evolved from $\mu_{0}=0.593\GeV$ with Eq.~\eqref{eq:evol}.}
\label{tab:evol}
\end{table}

In Table~\ref{tab:evol}, we present $e_{2}$ and $F^{y}$ from the model scale up to $Q^{2}=16\GeV^{2}$. Most of the
decrease takes place below $Q^{2}=2\GeV^{2}$, where the coupling runs fastest. The force falls to half of its
model-scale value between $Q^{2}=4$ and $5\GeV^{2}$. With the large-$N_{c}$ value $\gamma_{2}=6.5$, its magnitude
would be $4.5\%$ smaller at $Q^{2}=5\GeV^{2}$. A one-loop coupling, started from the same $\alpha_{s}(\mu_{0})$, gives $-5.76\MeVfm$ at
$Q^{2}=5\GeV^{2}$, so the result changes by about $10\%$ with the order of the running coupling.

\begin{figure*}[ht]
    \centering
    \begin{minipage}[c]{0.98\textwidth}
        (a)\includegraphics[width=7cm]{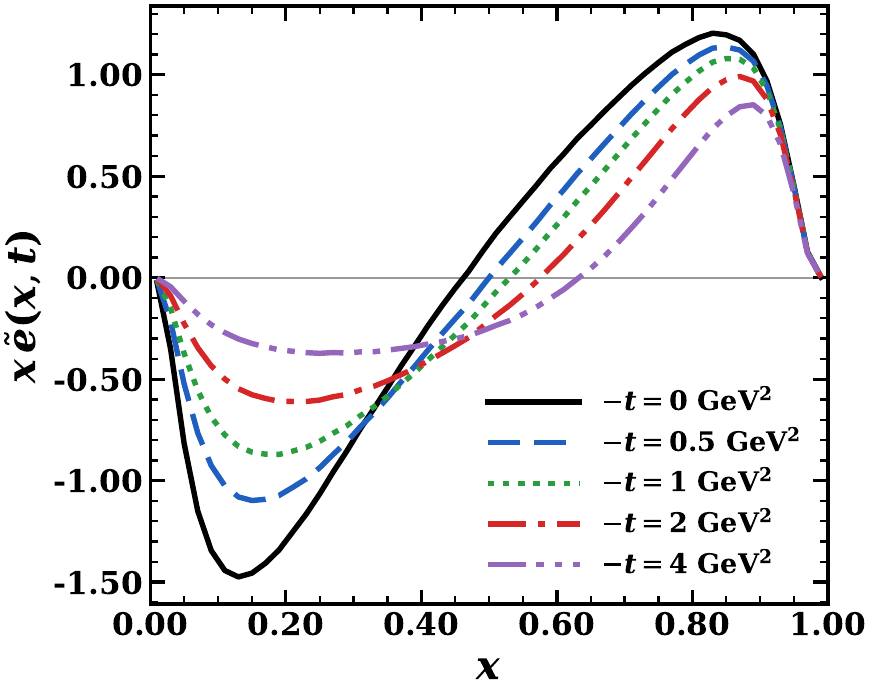}
        \hspace{0.03cm}
        (b)\includegraphics[width=7cm]{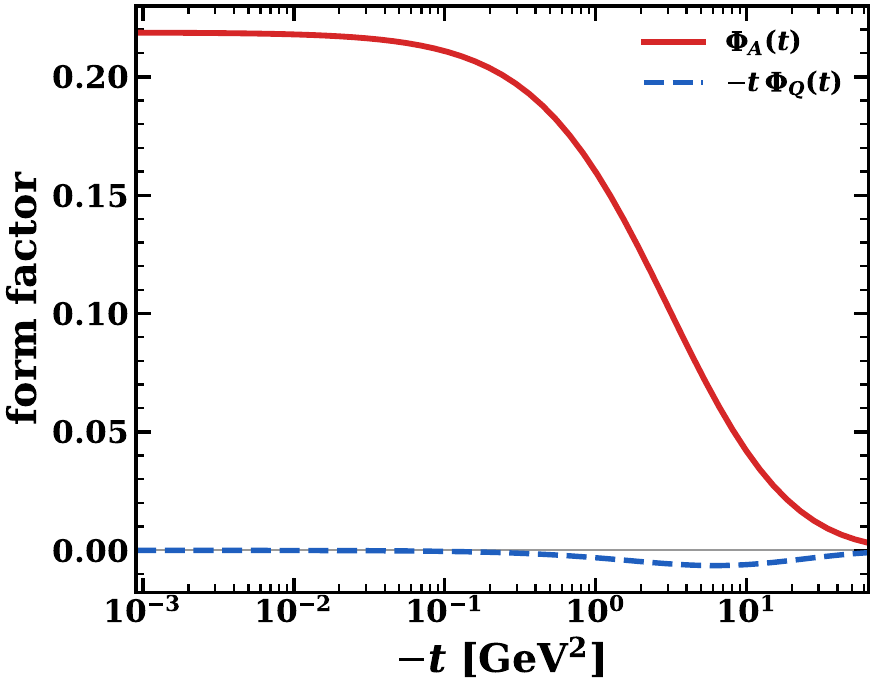}
    \end{minipage}
\caption{(a) Twist-3 GPD $x\,\tilde e(x,t)$ of the pion at the model scale for five values of $-t$. (b) Form factors
$\Phi_{A}(t)$ and $-t\,\Phi_{Q}(t)$ of Eq.~\eqref{eq:e2ij}.}
\label{fig:tomolines}
\end{figure*}

In Fig.~\ref{fig:tomolines}(a), we present $x\,\tilde e(x,t)$ for $-t$ from $0$ to $4\GeV^{2}$. Between $t=0$ and
$-t=4\GeV^{2}$, the negative region at small $x$ decreases in magnitude by a factor of four, to a minimum of $-0.37$, while
the positive region at large $x$ decreases only to a maximum of $0.85$, and the node moves from $x=0.46$ to $0.63$. The weaker $t$
dependence at large $x$ means that this part of the correlation is more concentrated near the center of the pion.

In Fig.~\ref{fig:tomolines}(b), we present the two form factors of Eq.~\eqref{eq:e2ij}. The monopole form
factor falls from $\Phi_{A}(0)=0.219$ to $0.160$ at $-t=1\GeV^{2}$ and to $0.051$ at $-t=8\GeV^{2}$. The quadrupole
form factor is small. For $\bm\Delta_{\perp}$ along $\hat x$, the difference $e_{2}^{xx}-e_{2}^{yy}=-t\,\Phi_{Q}(t)$ is
about one percent of $\Phi_{A}$ at $-t=0.5\GeV^{2}$. Its magnitude is largest near $-t\simeq6.6\GeV^{2}$, where it is
about one tenth of $\Phi_{A}$, and the ratio to $\Phi_{A}$ grows to about one third at $-t=64\GeV^{2}$, where $\Phi_{A}$ has fallen to
$1.4\%$ of its value at $t=0$. In the transverse plane, the quadrupole term changes the force by at most $15\%$, near
$b\simeq0.2\,\mathrm{fm}$, so the force depends mainly on the distance from the center of the pion.

\begin{figure*}[ht]
    \centering
    \begin{minipage}[c]{0.98\textwidth}
        (a)\includegraphics[width=7cm]{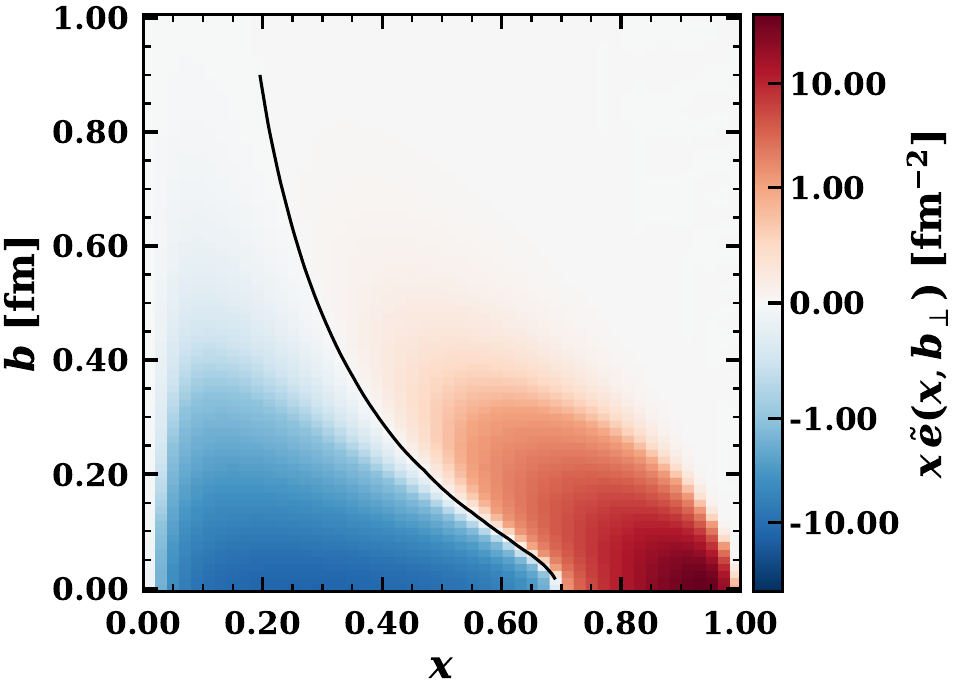}
        \hspace{0.03cm}
        (b)\includegraphics[width=7cm]{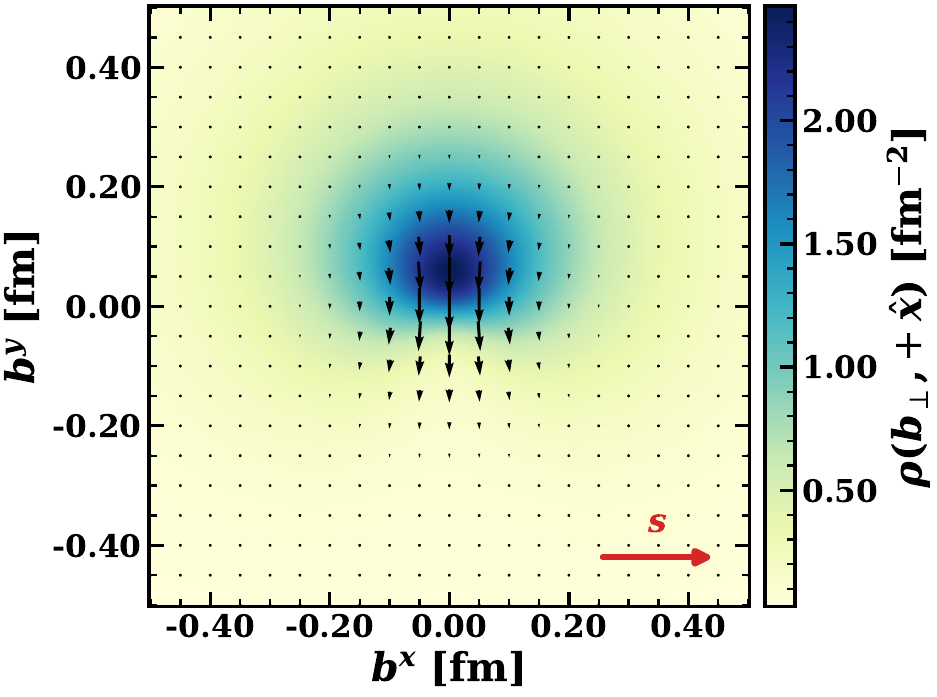}
    \end{minipage}
\caption{Transverse plane at the model scale. (a) $x\,\tilde e(x,\bm b_{\perp})$ on a symmetric logarithmic color scale,
with the solid line where it changes sign. (b) Spin-dependent force density $\bm F(\bm b_{\perp})$ of Eq.~\eqref{eq:fb} on a quark
polarized along $+\hat x$ (arrows) over the density $\rho(\bm b_{\perp},+\hat x)$ of Eq.~\eqref{eq:rho} (color). The red arrow shows the
direction of the quark spin, and an arrow length of $0.05\,\mathrm{fm}$ corresponds to $100\,\mathrm{MeV/fm^{3}}$.}
\label{fig:tomob}
\end{figure*}

Figure~\ref{fig:tomob} shows where the force acts. In panel (a), the node of $x\,\tilde e(x,\bm b_{\perp})$ moves from
$x=0.70$ at the center to $x\simeq0.2$ at $b=1\,\mathrm{fm}$. The positive part comes from quarks with large $x$ near
the center, and the negative part from quarks with smaller $x$ farther out, as expected from the $t$ dependence in
Fig.~\ref{fig:tomolines}(a). In panel (b), we present the force together with the density of quarks polarized along
$+\hat x$. The force points along $-\hat y$ wherever it is sizable. At the center,
$F^{y}(\bm b_{\perp})=-168\,\mathrm{MeV/fm^{3}}$, and its integral over the plane reproduces Eq.~\eqref{eq:result}. The mean square radius of
the force distribution, $\langle\bm b_{\perp}^{2}\rangle_{F}=0.058\,\mathrm{fm^{2}}$, is five times smaller than that of
the quark density, $0.294\,\mathrm{fm^{2}}$. The force acts in the central region of the pion, with a
root-mean-square radius of $0.24\,\mathrm{fm}$, where the quark and gluon of the $|q\bar qg\rangle$ sector overlap
with the $|q\bar q\rangle$ sector. The polarized quarks
themselves are shifted along $+\hat y$ by $\langle b^{y}\rangle=E_{T}(t=0)/(2M_{\pi})=0.161\,\mathrm{fm}$, which is
consistent with the lattice value $0.151(24)\,\mathrm{fm}$~\cite{QCDSF:2007ifr}. The force is therefore opposite to
this average shift, as expected if an attractive final-state interaction is behind the Boer--Mulders
effect~\cite{Burkardt:2008ps,Brodsky:2002cx,Zhang:2026wmn}.

\section{Conclusion}
\label{sec:conclusion}

In this work, we have calculated the transverse color force on a transversely polarized $u$ quark in $\pi^{+}$
using the light-cone quark model with one dynamical gluon. In this model, the pion state contains a $|q\bar qg\rangle$ sector in
addition to the valence $|q\bar q\rangle$ sector, and the gluon is emitted and absorbed by the valence quark and
antiquark through the quark--gluon vertex of light-front QCD. The genuine twist-3 part of $e(x)$ is the overlap of the
two sectors, in which the gluon is absorbed by the struck quark, and it reproduces the one-loop result for a dressed
quark. It is negative at small $x$ and positive at large $x$, because the two terms of the overlap place the
struck quark at $x_{q}$ and at the larger momentum fraction $x_{q}+x_{g}$ with opposite signs. This shape agrees with recent DSE results.

The force is proportional to the $x^{2}$ moment of $\tilde e(x)$, which is the overlap weighted with the momentum
fraction of the absorbed gluon. It is $-10.80\MeVfm$ at the model scale and $-5.26\MeVfm$ at $Q^{2}=5\GeV^{2}$. Quarks with small and large momentum fractions
are pushed in opposite directions, and the quarks with large momentum fractions dominate the total. From the twist-3 GPD
at zero skewness, we have obtained the force in the transverse plane. It has a root-mean-square radius of
$0.24\,\mathrm{fm}$ and points opposite to the $0.161\,\mathrm{fm}$ average shift of the polarized quarks, as expected
for an attractive final-state interaction. A lattice QCD calculation of the local operator $\bar\psi\,\sigma^{+i}g_{s}G^{+i}\psi$ in the
pion would test both the sign and the size of the force. When the field strength is integrated along the path of the struck quark, the correlator gives the
Boer--Mulders shift in semi-inclusive DIS. In Drell--Yan production, the gauge link points to the past instead of
the future, and the Boer--Mulders function changes sign~\cite{Collins:2002kn,Engelhardt:2015xja}. This sign change has
to be included when the Boer--Mulders shift obtained from the force is used for the $\cos2\phi$ asymmetry of
pion-induced Drell--Yan production.

\section{Acknowledgments}
The author thanks Prof.~Ross D.~Young for discussions during Pacific Spin 2026.

\appendix
\section{Tensor decomposition of \texorpdfstring{$e_{2}^{ij}$}{e2ij}}
\label{app:tensor}

We write the matrix element of Eq.~\eqref{eq:localij} with all four indices free,
\begin{equation}
\begin{split}
  W^{\mu\nu,\rho\tau}&=\big\langle p'\big|\bar\psi\,\sigma^{\mu\nu}\,g_{s}G^{\rho\tau}\psi\big|p\big\rangle ,\\
  4M_{\pi}P^{+}P^{+}e_{2}^{ij}&=-W^{+i,+j},
\end{split}
  \label{eq:Wdef}
\end{equation}
and follow the method of Ref.~\cite{Zhang:2026wmn}. The operator is local, so $W$ is a Lorentz tensor built from
$P=(p+p')/2$, $\Delta=p'-p$, and $g^{\mu\nu}$, antisymmetric in $(\mu\nu)$ and in $(\rho\tau)$. For spin zero, the coefficients depend only on $t$. Parity excludes $\epsilon^{\mu\nu\rho\tau}$, because $\sigma^{\mu\nu}$ and
$G^{\rho\tau}$ are true tensors. The operator is hermitian and even under time reversal, so the coefficients are real and structures odd in $\Delta$ drop out, as for the energy-momentum tensor. With
\begin{equation}
  \big[g^{\mu\rho}X^{\nu\tau}\big]_{A}=g^{\mu\rho}X^{\nu\tau}-g^{\nu\rho}X^{\mu\tau}-g^{\mu\tau}X^{\nu\rho}
  +g^{\nu\tau}X^{\mu\rho} ,
  \label{eq:antisym}
\end{equation}
the allowed structures are
\begin{equation}
\begin{split}
  W^{\mu\nu,\rho\tau}=&\;M_{\pi}^{3}\big(g^{\mu\rho}g^{\nu\tau}-g^{\mu\tau}g^{\nu\rho}\big)A_{1}(t)
  +M_{\pi}\big[g^{\mu\rho}P^{\nu}P^{\tau}\big]_{A}A_{2}(t)\\
  &+M_{\pi}\big[g^{\mu\rho}\Delta^{\nu}\Delta^{\tau}\big]_{A}A_{3}(t)
  +\frac{1}{M_{\pi}}\big(P^{\mu}\Delta^{\nu}-P^{\nu}\Delta^{\mu}\big)
  \big(P^{\rho}\Delta^{\tau}-P^{\tau}\Delta^{\rho}\big)A_{4}(t),
\end{split}
  \label{eq:Wcov}
\end{equation}
with four real form factors $A_{1}(t),\dots,A_{4}(t)$.

We now take $\mu=\rho=+$ in the frame of Sec.~\ref{sec:force}, where $\bm P_{\perp}=0$ and $\Delta^{+}=\Delta^{-}=0$.
With $v^{\pm}=v^{0}\pm v^{3}$, we have $g^{+-}=2$, $g^{ij}=-\delta^{ij}$, and $g^{++}=g^{+i}=0$, so the $A_{1}$ and
$A_{3}$ structures vanish, $[g^{\mu\rho}P^{\nu}P^{\tau}]_{A}$ becomes $-\delta^{ij}P^{+}P^{+}$, and the $A_{4}$ structure
gives $P^{+}P^{+}\Delta^{i}\Delta^{j}$. Therefore,
\begin{equation}
  W^{+i,+j}=P^{+}P^{+}\Big[-M_{\pi}\,\delta^{ij}A_{2}(t)+\frac{\Delta^{i}\Delta^{j}}{M_{\pi}}\,A_{4}(t)\Big],
  \label{eq:Wpp}
\end{equation}
and Eq.~\eqref{eq:Wdef} gives
\begin{equation}
  e_{2}^{ij}(\bm\Delta_{\perp})=\tfrac14\,\delta^{ij}A_{2}(t)-\frac{\Delta^{i}\Delta^{j}}{4M_{\pi}^{2}}\,A_{4}(t) .
  \label{eq:e2ijA}
\end{equation}
After the trace is separated, this is Eq.~\eqref{eq:e2ij} with
\begin{equation}
  \Phi_{Q}(t)=-\frac{A_{4}(t)}{4M_{\pi}^{2}},\qquad
  \Phi_{A}(t)=\tfrac12A_{2}(t)+\frac{t}{4M_{\pi}^{2}}\,A_{4}(t) ,
  \label{eq:PhiA}
\end{equation}
and the trace $e_{2}^{xx}+e_{2}^{yy}=\Phi_{A}(t)$ is the off-forward form of $e_{2}$, so $\Phi_{A}(0)=e_{2}$. The form
factors $A_{1}$ and $A_{3}$ do not enter at zero skewness. The $x^{2}$ moment of $\tilde e(x,t)$ gives only the trace
$\Phi_{A}$, and the traceless part of $e_{2}^{ij}$ gives $\Phi_{Q}$, so both are needed to determine $A_{2}$ and $A_{4}$. A
term $\epsilon^{ij}\Phi_{E}(t)$ would require a pseudovector and is absent for spin zero. In the notation of
Ref.~\cite{Zhang:2026wmn}, $A_{4}$ and $A_{2}$ correspond, up to normalization, to $\Phi_{1}$ and $\Phi_{2}$.

\end{document}